%% file: JCIN_preprint.tex
\documentclass{fairmeta}
\usepackage{amsmath}
\usepackage{enumerate} 
\usepackage{bm}
\usepackage{floatflt}
\usepackage{algpseudocode}
\usepackage{amsfonts}
\usepackage{amsthm}
\usepackage{tabularx}
\usepackage{array}

\ifPDFTeX
  \usepackage{newtxtt}
\else
\fi
\usepackage{colortbl} 
\usepackage[noabbrev,nameinlink]{cleveref}
\usepackage{diagbox} 
\ifPDFTeX
  \usepackage[utf8]{inputenc}
\fi
\usepackage{textgreek}
\usepackage{colortbl}
\usepackage{nicematrix}
\usepackage{makecell}
\usepackage{float}
\usepackage{caption}
\usepackage{subcaption}
\pretocmd{\section}{\FloatBarrier}{}{}

\usepackage{tcolorbox}
\usepackage{amssymb}
\usepackage{xspace}
\usepackage{wrapfig}
\usepackage{adjustbox}
\usepackage{tabularx}
\usepackage{booktabs}
\usepackage{mathtools}
\usepackage{wrapfig}
\usepackage{amssymb}
\usepackage{graphicx}
\usepackage{xurl}

\usepackage{silence}
\makeatletter
\patchcmd{\wrong@fontshape}{\@gobbletwo}{}{}{}
\makeatother
\definecolor{upColor}{RGB}{17,138,21}
\definecolor{downColor}{RGB}{174,36,67}

\newtheorem{theorem}{Theorem}

\newtheorem{remark1}[theorem]{Remark}

\title{Beyond Generations: Toward Self-Evolving Agentic Wireless Networks}
\author{Jun Zhang, Jiajia Guo, Yumeng Zhang, Chenghong Bian, Chaozheng Wen, Wangqian Chen}
\affiliation{Hong Kong University of Science and Technology}
\metadata[Correspondence to]{Jun Zhang (\email{eejzhang@ust.hk})}

\begin{document}

\abstract{
Generation-driven evolution has successfully advanced wireless networks from 1G to 5G, through coordinated research, standardization, and engineering efforts. While this model has enabled substantial progress, it is increasingly challenged by the continuous emergence of new applications, the need for sustained improvements in operational efficiency, and the rapidly changing service requirements. This paper advocates a shift toward \textit{self-evolving agentic wireless networks} that autonomously identify development objectives, proactively develop candidate solutions, and effectively validate the resulting architecture, while explicitly clarifying on new roles of human researchers and engineers. The vision encompasses along two capability dimensions: \textit{depth evolution}, which continually enhances key performance metrics, and \textit{breadth evolution}, which extends the range of supported services and applications.  {We present an architecture for realizing self-evolving agentic wireless networks, building on existing agentic capabilities and extending them toward self-evolution through autonomous capability development, sandbox-based validation, real-world testing, and retention of validated updates.} Three representative case studies illustrate complementary technical foundations of the proposed framework, followed by discussion of open challenges. Overall, our vision fundamentally shifts the focus from designing successive network generations to designing networks that continually expand their capabilities and improve their performance.
}

\maketitle

\section{Introduction}

\label{sec:introduction}

\begin{figure*}[!htbp]
    \centering
    \includegraphics[width=0.90\linewidth]{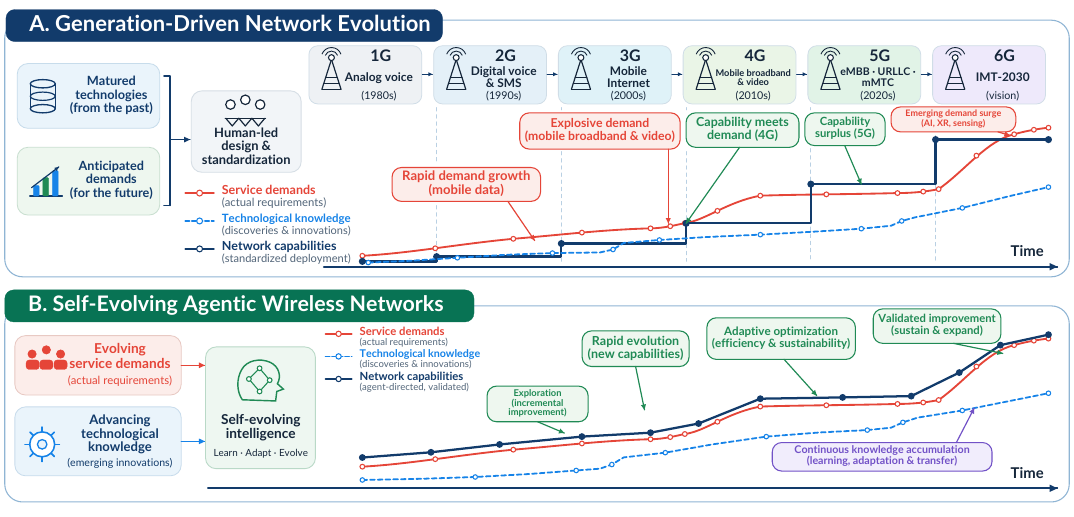}
    \caption{Conceptual illustration of the shift from
    generation-driven development to self-evolving
    agentic wireless networks.
    Generation-driven networks rely primarily on
    planned capability upgrades, whereas self-evolving
    networks seek to improve and extend their capabilities
    throughout their operational lifetime in response to
    emerging service requirements and technological advances.}
    \label{fig:paradigm_shift}
\end{figure*}

From 1G through 5G, mobile communications have advanced
through successive generations, each supported by years
of coordinated research, standardization, and
engineering~\cite{Ekstrom2006LTE,Andrews2014What5G}.
The ongoing development of 6G under the IMT-2030 framework
follows the same generational approach~\cite{
Giordani20206G,ITUR2023M2160}.
While this approach has enabled remarkable technical
progress and global interoperability, it requires
major network capabilities to be envisioned and developed
well before deployment. Yet neither future service
demands nor technological opportunities can be fully
anticipated at the design stage.
For example, early 5G visions emphasized immersive
communications, the tactile Internet, and autonomous
driving~\cite{GSMA2014Understanding5G}, yet mobile
broadband remains the primary commercial use case
of 5G~\cite{Deloitte2025Telecom}.
Meanwhile, in 2017, GSMA Intelligence projected
1.1 billion 5G mobile broadband connections for 2025,
whereas global 5G connections exceeded 2.7 billion
by the end of 2025~\cite{
GSMA2017The5GEra,GSMA2026Connectivity}.
As 6G takes shape, it is worth asking whether
successive generations should remain the primary
means of advancing wireless network capabilities.
In particular, \textit{will there still be a need for 7G?}

Both service requirements and the technologies
used to meet them continue to evolve after
a wireless network is deployed \cite{Chen2025Rel19}.
On the one hand, emerging applications and changing
service requirements may demand capabilities beyond
those initially supported \cite{ITUR2023M2160,11680397,Jiang2026AIGlasses}.
On the other hand, advances in communication algorithms \cite{Zhang2026ELAAPilot},
computing \cite{11429524}, and artificial intelligence (AI) \cite{11258087},  help to better meet existing requirements, even when
services and operating conditions remain unchanged \cite{11258087,11429524,11680397}.
Wireless networks actually evolve within each generation
through successive standards releases, software upgrades,
and implementation-level improvements \cite{11690688,11311690}.
However, the scope of such evolution remains constrained
by the underlying system design.
Fundamental technological advances that cannot be
accommodated within existing network architectures
or standardized interfaces may have to await the
next generation of wireless networks \cite{Cagenius2023Architecture}.
Moreover, much of the research and engineering
underlying network capability development remains
separate from network operation \cite{Kim2026RAppDevelopment}.

Recent advances in AI offer new opportunities to
reconsider how wireless systems should be designed,
operated, and evolved.
Research on intelligent wireless communications has
progressed from self-organizing networks and
learning-based physical-layer processing to
AI-native air interfaces~\cite{
Jorguseski2014SON,OShea2017DeepLearning,
Hoydis2021AINative,Guo2026LargeAI}.
For example, the 3rd Generation Partnership Project
(3GPP) initiated studies on AI and machine learning
(ML) for the New Radio (NR) air interface in
Release~18, covering channel state information (CSI)
feedback, beam management, and positioning, followed
by normative work in Release~19~\cite{
ThreeGPPTR38843,ThreeGPPRel19AIML}.
Meanwhile, advances in world models have enabled
AI systems to learn representations of their
environments and predict the consequences of
candidate actions~\cite{Ha2018WorldModels,Hafner2025Dreamer}.
Recent research on wireless world models has begun
to extend this approach to the prediction of
wireless propagation and channel dynamics~\cite{
WirelessWorldModel2026}.
Beyond prediction and decision-making, recent work
on automated algorithm discovery and agentic systems
has demonstrated how algorithms, learning rules,
and executable workflows can be discovered and
improved through iterative generation and
evaluation~\cite{
Oh2025RLDiscovery,RomeraParedes2024FunSearch,
Hu2025ADAS}.
Research on recursive self-improvement (RSI)
further explores how AI agents can improve not
only their task performance but also the procedures
through which they improve themselves~\cite{
Zhang2025DGM,Yin2025GodelAgent}.
Wireless communications offer a promising setting
for exploring these advances, as operational
measurements can reveal performance limitations,
while simulations and controlled experiments
provide means of evaluating candidate solutions.
Together, these developments suggest that AI could
contribute not only to the design and operation
of wireless networks but also to the continued
development of their capabilities after deployment.


Against this background, this article presents a vision of \emph{self-evolving agentic wireless networks}, in which deployed networks autonomously advance their capabilities throughout their operational lifetime. Fig.~\ref{fig:paradigm_shift} illustrates this envisioned shift, while Table~\ref{tab:paradigm_comparison} summarizes its differences from generation-driven development.
In this article, we first define agentic self-evolution, distinguish it from related approaches, and introduce its two complementary dimensions, \emph{depth} and \emph{breadth evolution}, together with the evolving roles of human stakeholders. We then present a hierarchical architecture that builds on existing agentic capabilities and extends them toward self-evolution through autonomous capability development, sandbox-based validation supported by wireless world models, real-world testing, and retention of validated updates. Three representative case studies illustrate complementary technical foundations in wireless world modeling, algorithm development, and agent workflow design. Finally, we discuss open research challenges in human expertise and accountability, reliable and secure development data, validation of sustained capability gains, and deployment costs and compatibility.

\begin{table*}[!htbp]
\centering
\caption{Comparison of generation-driven and
self-evolving wireless network paradigms.}
\label{tab:paradigm_comparison}
\renewcommand{\arraystretch}{1.4}
\footnotesize

\begin{tabularx}{0.9\textwidth}{@{}l>{\raggedright\arraybackslash}X>{\raggedright\arraybackslash}X@{}}
\toprule

\textbf{Dimension}
& \textbf{Generation-Driven Paradigm}
& \textbf{Self-Evolving Paradigm} \\

\midrule

Development Logic
& Long-term planning and periodic upgrades
& Continuous capability development throughout
the network lifecycle \\

Evolution Drivers
& Service requirements and technological advances
& Service requirements, technological advances,
and accumulated operational experience \\

Capability Evolution
& Improvement and expansion through externally
developed upgrades
& Network-directed improvement and expansion
of capabilities \\

Innovation Mechanism
& Human-led research, design, and standardization
& Agentic discovery and development under
human oversight \\

Validation and Integration
& Engineering validation and compliance with
standardized requirements
& Iterative validation and integration within
applicable constraints \\

\bottomrule
\end{tabularx}
\end{table*}

\section{Foundation of Self-Evolving Agentic Wireless Networks}
\label{sec:self-evolution}
\begin{figure*}[!htbp]
    \centering
    \includegraphics[width=0.85\textwidth]{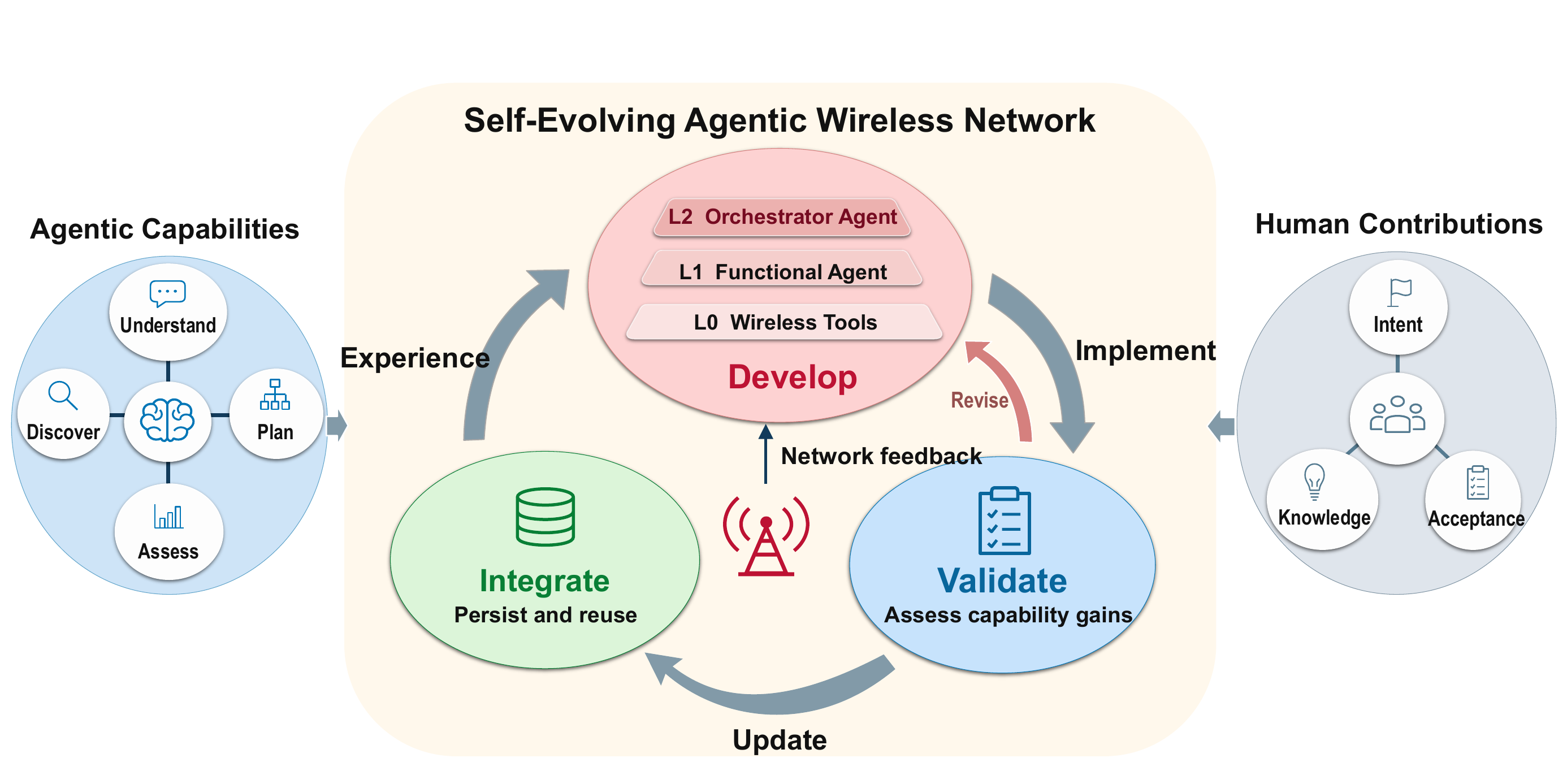}
    \caption{Concept of agentic self-evolving wireless networks. Agentic intelligence enables a wireless network to direct its own capability development, while self-evolution turns individual capability updates into sustained network-wide capability advancement, without relying on predefined generational upgrade cycles. }
    \label{fig:definition}
\end{figure*}
This section establishes the conceptual foundations of self-evolving agentic wireless networks by first defining the concept and clarifying how it differs from related paradigms in Sec \ref{sec: 2.1}. We then introduce depth and breadth evolution as two complementary dimensions that provide a unifying yet flexible characterization of self-evolving capabilities in Section \ref{sec: 2.2}. Finally, in Section \ref{sec: 2.3}, we discuss the new roles of human researchers and engineers in future self-evolving agentic networks.

\input{sections/2.1_Definition_and_Conceptual_Distinction}

\input{sections/2.2_Two_Complementary.tex}

\input{sections/2.3_Human_roles_in_agentic_self_evolving_networks}
\input{sections/section3}

\input{sections/section4}

\input{sections/section6_challenges.tex}

\FloatBarrier
\bibliographystyle{plainnat}
\bibliography{reference2}

\end{document}

%% file: sections/2.1_Definition_and_Conceptual_Distinction.tex
\subsection{Definition and Conceptual Distinction}\label{sec: 2.1}

A \textit{self-evolving agentic wireless network}, at a high level, is a network that autonomously advances its own capabilities over time, to better meet existing needs and address emerging needs without requiring detailed human guidance or task-specific evaluation criteria. Fig.~\ref{fig:definition} illustrates the main conceptual components. The network draws on \textit{agentic intelligence} and \textit{human contributions} to organize sustained capability development beyond isolated updates. Specifically, \textit{agentic intelligence} provides access to the capabilities from interpreting and inferring intent, discovering opportunities, to planning actions and assessing outcomes,  {which will be detailed in Section \ref{sec:wireless-agents}}. In contrast, \textit{human contributions} supply high-level intent, whose concrete examples will be illustrated in Section \ref{sec: 2.3}.


Building on these inputs, the proposed \textbf{self-evolving agentic wireless network} applies agentic intelligence to evolve its own capabilities through a closed loop of \textit{development}, \textit{validation}, and \textit{integration}. During \textit{development}, the network generates candidate changes by refining available tools and agents or reconsidering their underlying designs when existing capabilities are insufficient. Changes can range from updating tool configurations to revising models, algorithms, policies, network mechanisms, or workflows. At higher levels, these changes may also refine the network agent's own improvement strategies. \textit{Validation} assesses whether candidate changes deliver capability gains under relevant wireless conditions, in virtual sandboxes or real-world settings. Its results can also feed back into the development process. Through \textit{integration}, the network incorporates validated changes into subsequent operation and preserves them as reusable capabilities. Accumulated experience then informs subsequent objectives and plans, supporting further agent development and refinement. Together, these activities enable the network to improve and extend its capabilities over successive cycles, as discussed in the next section.

The proposed \textit{self-evolving agentic wireless network} builds upon, rather than replaces, established and emerging approaches to network optimization, adaptation, autonomy and evolution. Table~\ref{tab:related-paradigms} organizes related concepts into \textit{enabling approaches}, \textit{networking paradigms}, and \textit{evolution concepts}, summarizing their contributions to this vision and clarifying the additional emphasis of our definition.

\begin{table*}[!t]
\centering
\caption{Related concepts and approaches: focus, distinctions,
and roles in agentic self-evolution.}
\label{tab:related-paradigms}
\small
\renewcommand{\arraystretch}{1.15}

\begin{tabularx}{\textwidth}{
    @{}
    >{\raggedright\arraybackslash}p{0.13\textwidth}
    >{\raggedright\arraybackslash}p{0.53\textwidth}
    >{\raggedright\arraybackslash}X
    @{}
}
\toprule
Related concept  &
Focus and distinction &
Role in our vision \\
\midrule

\multicolumn{3}{@{}c@{}}{\textbf{Enabling approaches}} \\
\addlinespace[2pt]

Optimization &
Searches for effective solutions under specified objectives,
whereas our vision also addresses autonomous objective
formulation and persistent capability development. &
A callable technique for refining solutions and
exploring alternative designs. \\
\addlinespace

Adaptation &
Responds to changing conditions, whereas our emphasis is
on capability changes that remain useful beyond
individual responses. &
Enables adjustments to evolving requirements,
tasks, and environments. \\
\addlinespace

Continual learning &
Acquires and retains knowledge over time, whereas our
vision also allows capability changes without model training. &
Supports model updates and reuse of
accumulated knowledge. \\
\addlinespace

\midrule
\multicolumn{3}{@{}c@{}}{\textbf{Networking paradigms}} \\
\addlinespace[2pt]
Self-organizing networks &
Automate configuration, optimization, and fault recovery,
whereas our vision emphasizes agent-directed development
and retention of capabilities. &
Provide reusable network functions that agents
can invoke and refine. \\
\addlinespace

Intent-based networking &
Translates high-level intent into network actions,
whereas our vision also addresses the development of
capabilities needed to fulfill that intent. &
Connects human intent to actionable tasks
and service requirements. \\
\addlinespace

Autonomous networking &
Enables network operation with reduced human intervention,
whereas our vision extends autonomy to capability development. &
Provides a foundation for autonomous operation
under high-level intent. \\
\addlinespace

Agentic networks &
Use reasoning, planning, and coordinated action for network
tasks, whereas our vision further emphasizes persistent
capability changes. &
Enables need discovery, objective formulation,
and development planning. \\
\addlinespace

\midrule
\multicolumn{3}{@{}c@{}}{\textbf{Evolution concepts}} \\
\addlinespace[2pt]

Self-evolution &
Develops and retains capabilities over time, potentially
under predefined goals, whereas our vision adds agentic
direction of capability development. &
Provides the persistent capability-change aspect
of our vision. \\
\addlinespace

Recursive self-evolution  &
Extends evolution to the processes that produce future
capability changes, beyond the requirements of our
current definition. &
Further improve development strategies,
agent workflows, and evaluation. \\

\bottomrule
\end{tabularx}
\end{table*}

%% file: sections/2.2_Two_Complementary.tex
\subsection{Self-Evolving Dimensions}
\label{sec: 2.2}
 \begin{figure}[!htbp]
    \centering
    \includegraphics[width=0.58\textwidth]{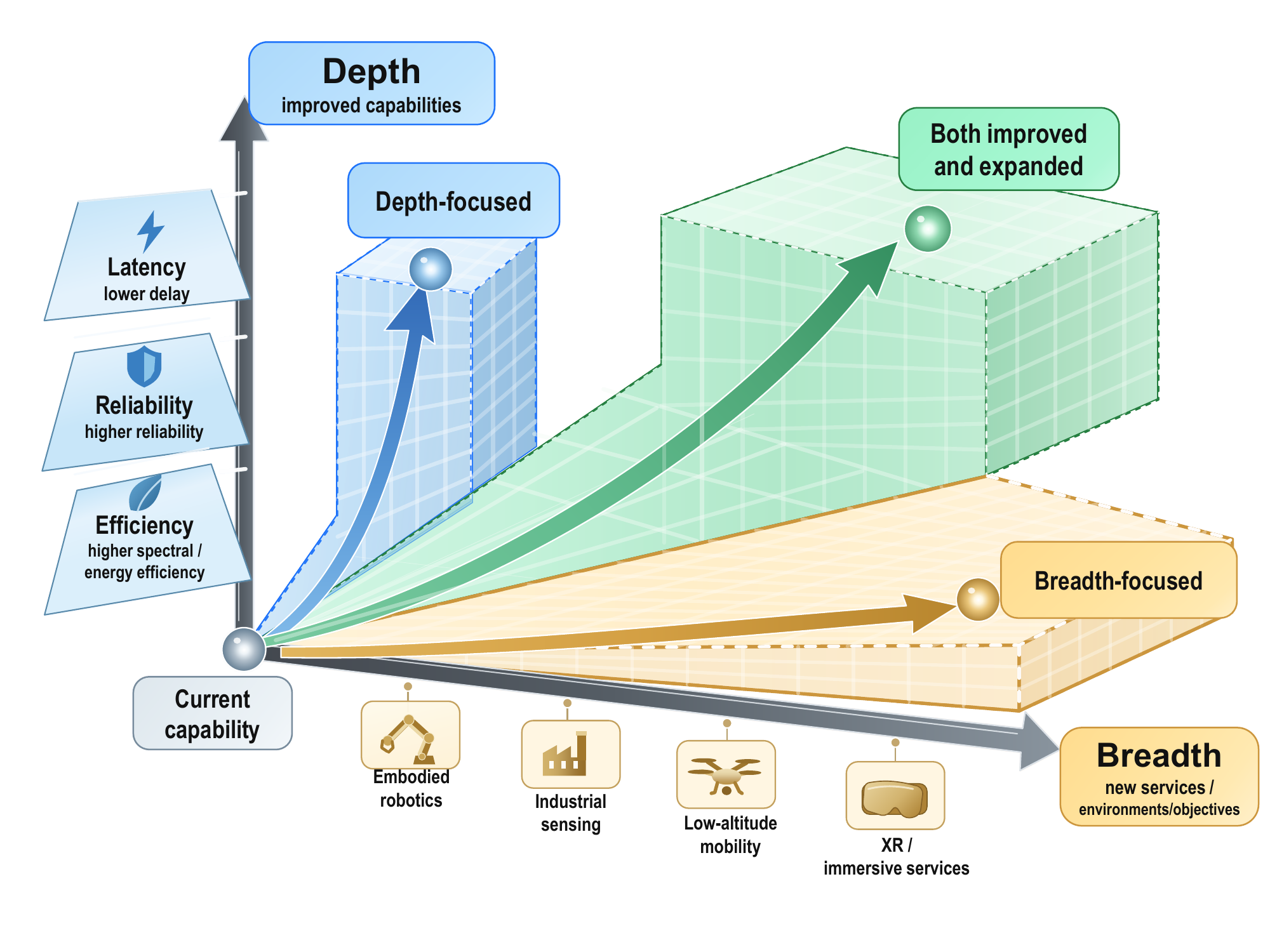}
    \caption{Two complementary dimensions of network capability evolution: depth and breadth.}
    \label{fig:capbility_dimensions}
\end{figure}
Self-evolving agentic wireless networks advance along two complementary dimensions: \textit{depth} evolution, which improves existing capabilities, and \textit{breadth} evolution, which extends the range of supported capabilities.  {Throughout the self-evolution process, these dimensions characterize the cumulative outcomes of network capability development guided by meta-agents, capturing progress along either dimension or both, as illustrated in Fig.~\ref{fig:capbility_dimensions}. Each dimension is discussed in detail below.}

\textbf{Depth evolution} focuses on continuously improving established capabilities through accumulated experience. 
Agents identify performance bottlenecks and refine configurations, models, algorithms, or workflows, leveraging wireless world models and experimental tools to assess candidate improvements. Operational feedback validates their effectiveness, allowing successful changes to be retained and progressively enhance energy efficiency, reliability, latency, spectral efficiency, and resource utilization throughout the network's lifetime. An analogy can be made to the discrete update in the traditional generation-driven paradigm, e.g., from 5G to 5G-Advanced.

\textbf{Breadth evolution} focuses on expanding network capabilities to support emerging service requirements, applications, and operating conditions. Agents identify gaps in existing capabilities and determine whether to reuse available components, compose multiple functions, or develop new models, algorithms, and workflows. Candidate solutions are evaluated against service requirements and constraints, with validated capabilities retained for future reuse. This process progressively extends the range of tasks and conditions the network can support. In the generation-driven paradigm, such development needs to be preplanned, based on the predicted future demand, e.g., the introduction of the 3 key application scenarios in 5G.

The two dimensions are complementary rather than mutually exclusive. A newly developed capability may initially broaden the network's supported services and subsequently undergo depth-oriented refinement. An agentic self-evolving network must therefore determine not only how to improve a capability, but also when further refinement is insufficient and a new capability or a different composition is required. The resulting evolution process can be expressed as a recurring cycle of identifying unmet needs, selecting a development direction, proposing and evaluating candidate changes, and retaining validated capabilities for future operation.

%% file: sections/2.3_Human_roles_in_agentic_self_evolving_networks.tex
\subsection{Human roles in self-agentic networks}\label{sec: 2.3}
A self-evolving agentic network remains responsive to human instructions. It relieves humans of the need to provide detailed guidance or specify evaluation criteria for each capability update, while preserving their role in shaping \textit{intent}, providing \textit{knowledge}, and establishing \textit{acceptance requirements} for network evolution, as illustrated in Fig.~\ref{fig:definition}. Below, we illustrate each aspect through a representative stakeholder group, highlighting its new responsibilities and challenges within the proposed self-evolving agentic network.

Network operators, when providing \textbf{intent}, remain responsible for defining service offerings and meeting service commitments. One change is that they now need to provide and promote agentic interfaces through which consumers can express individual requirements, efficiently and economically. They also need to balance these requirements with the protection of commercially sensitive production information. This requires stricter, enforceable privacy and confidentiality terms that limit what an agent may disclose on a user's behalf and how subsequently the operator may process, retain, or reuse that information. 

Equipment vendors, for example, provide \textbf{knowledge} that network agents can assess and reuse. This knowledge ranges from high-level technical ideas to scenario-specific insights. They remain responsible for developing, testing, and deploying physical hardware, and for providing performance characteristics and operating constraints that inform subsequent network development.

 {Standards bodies define common architectures and establish \textbf{acceptance requirements} for interoperable network operation. Their evolving role includes expressing these requirements in forms that agents can interpret and specifying the evidence needed to demonstrate conformity as solutions change. As AI-enabled networks become more capable, standards bodies must take a more proactive role in guiding the direction of capability-oriented self-evolution, anticipating emerging risks, and defining the boundaries within which it can proceed safely. This requires a clear yet flexible assessment framework that sets explicit safety and reliability requirements for capability updates while preserving room for autonomous development.}

%% file: sections/section3.tex
\section{Architecture and Methodologies}
\label{sec:foundations}
 {Building on the concepts introduced in Section~II, this section presents a realizing architecture for our proposed self-evolving agentic wireless network. We first introduce the fundamental hierarchical architecture of an agentic wireless network and clarify the roles and interdependencies of its different layers in Section~\ref{sec:wireless-agents}. We then explain how this architecture is extended to enable network self-evolution in Section~\ref{sec:evolution-levels}.}


\subsection{Agentic Network Architecture}
\label{sec:wireless-agents}
\begin{figure}[!htbp]
    \centering
    \includegraphics[width=0.8\linewidth]{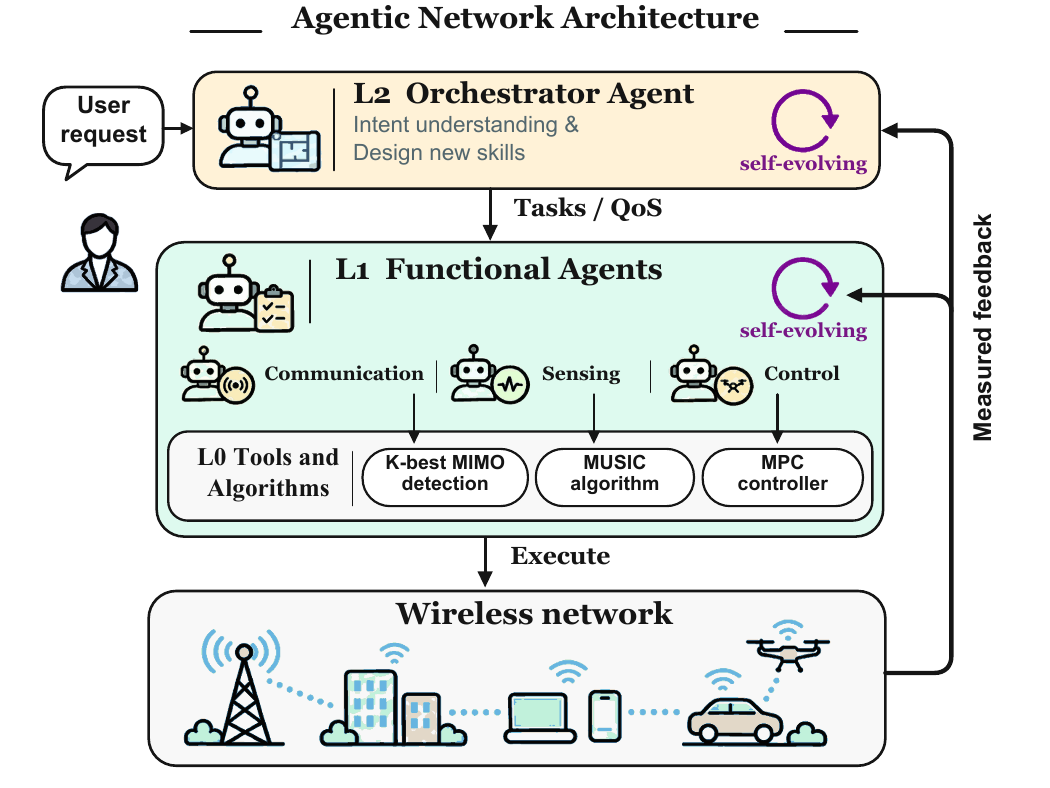}
    \caption{Agentic network architecture. The agent at L2 interprets user requests and specifies the required capabilities. L1 plans and executes workflows using the wireless tools and algorithms at L0. Measurements from the real wireless network are fed back to the agents at different levels to guide their self-evolution process.}
    \label{fig:agent-execution}
    \label{fig:agent-hierarchy}
    \label{fig:world-model-agent}
\end{figure}

An \emph{agentic wireless network} uses multiple agents to transform user requests into service workflows and carry them out using wireless tools and algorithms. Fig.~\ref{fig:agent-execution} illustrates the overall architecture, in which each \emph{agent} translates a service objective into decisions and tool calls, and observes their outcomes. The network uses these observations to improve its agents and tools over time. As shown in Fig.~\ref{fig:agent-execution}, the proposed architecture comprises three hierarchical levels, namely, L0, L1, and L2, where L0 provides wireless tools and algorithms, L1 plans and executes workflows, and L2 interprets user intent and designs capabilities. The execution process of the agentic network is illustrated in the following. 

\subsubsection{L0: Tools and Algorithms}
L0 serves as the basic layer of the agentic network, providing executable functions, algorithms, and interfaces that support workflow execution at L1 and capability design at L2. These tools provide concrete implementations of wireless functions that higher-layer agents can invoke through defined input and output interfaces. Executable functions may include multiple-input multiple-output (MIMO) detection, which estimates transmitted symbols from received signals and channel information. Algorithmic tools may include multiple signal classification (MUSIC)~\cite{Schmidt1986MUSIC} for estimating target angles from sensing echoes received by an antenna array. Interfaces may provide access to a model predictive control (MPC) controller, accepting state estimates and reference signals and returning control inputs. Notably, beyond individual tools, executable functions at L0 can also be organized into \emph{skills}. Each skill provides reusable instructions for using the associated tools, including input preparation, parameter selection, and output checks, and can be tailored to the needs of agents at higher layers.


\subsubsection{L1: Functional Agents}
\label{sec:execution-agents}
At L1, each \emph{functional agent} translates the functional tasks and execution requirements assigned by L2 into concrete execution plans using the tools and skills available at L0. Within this assigned scope, the agent determines the execution order of task steps, coordinates those that can run concurrently, defines retry conditions, and allocates transmission and computing resources within the available budget. Before each tool call, it verifies that the required data are available and the operating constraints are satisfied. It then invokes the configured tools, observes feedback from the real wireless network, and assesses the outcomes against the assigned requirements. The agent reports task outcomes and execution evidence to L2, while accumulated feedback guides subsequent refinement of its execution strategies and supports its self-evolution over time.

To be more specific, consider an unmanned aerial vehicle (UAV) service that combines site inspection and RF beacon bearing estimation. The agent at L1 plans the workflow comprising of sensing and communication tasks accordingly. The sensing task acquires in-phase and quadrature (IQ) snapshots and invokes the MUSIC algorithm to estimate the direction of the beacon. The communication task captures an image of the area of interest, then encodes and transmits it to the destination node. 
The agent is responsible for managing the execution of these tasks and ensuring that the service requirements are met. Take the sensing task as an example, the agent examines the confidence of the direction estimate together with the time and resources consumed. A low-confidence estimate can trigger additional acquisition of IQ signals and MUSIC invocation when the retry limit and remaining budgets permit. It passes valid intermediate results to downstream modules and records tool versions, settings, and measured KPIs until the task is completed or its infeasibility is established.  

\subsubsection{L2: Orchestrator Agent}
\label{sec: 3-2_Orchestrator Agent}
At L2, the \emph{orchestrator agent} translates a user's natural-language request into a structured service specification that guides workflow planning and execution at L1. It identifies the required functions and output formats, sets quality-of-service (QoS) targets, and specifies priorities and resource limits. L2 draws on current measurements, domain knowledge, and execution records with retrieval-augmented generation (RAG) supply relevant documentation and prior cases ~\cite{Lewis2020RAG}. For the UAV service described above, it specifies an error of the beacon direction at most $5^\circ$ and a $95$th-percentile end-to-end delay of at most $100$~ms, together with image-quality and control-link requirements.

The agent at L2 is also responsible to check whether the available agents, tools, and skills are feasible to meet the requirements of new tasks requested by the users. 
In particular, when an existing capability falls short, the agent at L2 develops an improved version of the corresponding skill, which corresponds to depth evolution. On the other hand, when the request requires a missing capability, the agent at L2 defines the necessary roles, interfaces and develops candidate skills, which falls to the catagory of breadth evolution. 
Take the aforementioned UAV service as an example, to achieve the missing capability of estimating the beacon direction, a new angle-of-arrival (AoA) estimation algorithm is designed which takes IQ snapshots and array geometry as inputs, and apply MUSIC algorithm to produce a direction estimate and an associated confidence score.

\subsection{Self-Evolution of the Agentic Network}
\label{sec:evolution-levels}
\begin{figure*}[!htbp]
    \centering
    \includegraphics[width=0.93\textwidth]{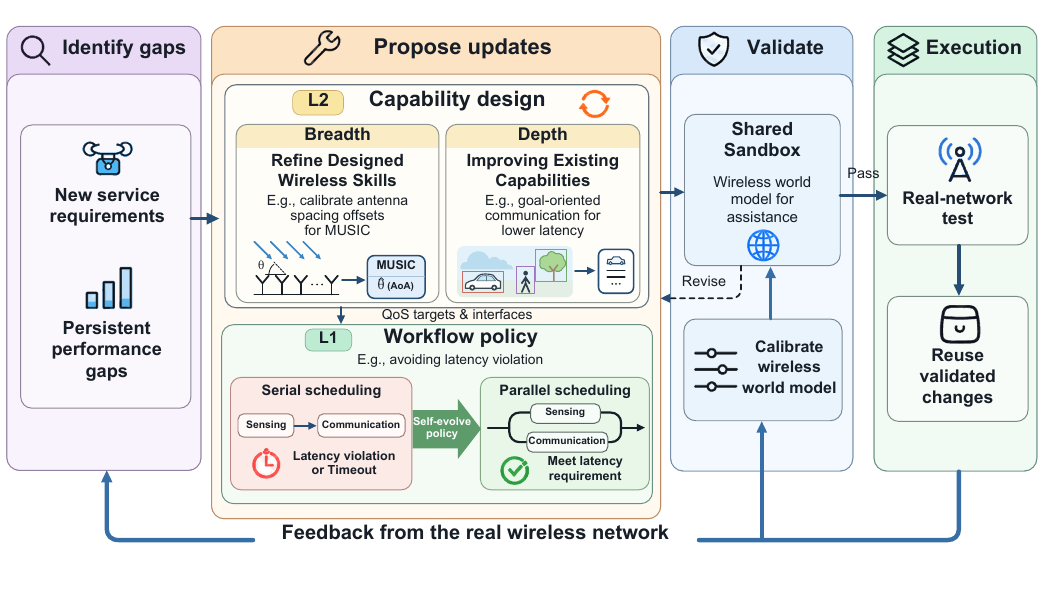}
    \caption{Self-evolution of the agents at L2 and L1. New service requirements and persistent performance gaps push the agents at L2 and L1 to update capability designs and revise workflow policies, respectively. Agents at different levels evaluate their proposed updates in a shared sandbox assisted by a wireless world model. Updates that pass sandbox validation are tested in the real wireless network and retained for reuse if they satisfy the requirements.}
    \label{fig:agent-self-evolution}
\end{figure*}

While Section~\ref{sec:wireless-agents} describes how L2 and L1 agents use existing capabilities to fulfill service requests, \emph{self-evolution} goes a step further by enabling these agents to autonomously develop, validate, and retain improvements to their own capabilities over time. As illustrated in Fig.~\ref{fig:agent-self-evolution}, new service requirements and persistent performance gaps trigger self-evolution at two levels. At L2, the orchestrator agent improves its capability design by refining existing skills or developing new ones, supporting depth and breadth evolution. At L1, functional agents improve their workflow and execution policies to better meet service requirements. Rather than directly deploying candidate updates, both levels use a shared sandbox, assisted by a wireless world model, for virtual validation and iterative refinement. Updates that pass sandbox validation are further tested in the real wireless network before being integrated and retained for subsequent operation. Feedback from real-world execution also informs future capability development and supports calibration of the wireless world model, forming a continuous self-evolution loop.

\subsubsection{Evolution of the Functional Agents}
\label{sec:evolution-depth}
\label{sec:evolution-execution}

 {At L1, performance degradation or unsatisfied QoS targets trigger self-improvement of the corresponding agent. Possible updates include workflow architectures, scheduling policies, and suitable parameter selections for the algorithms in L0 given channel conditions and remaining resources. For instance, consider the aforementioned UAV service, where sensing and image-delivery tasks are initially executed sequentially despite having no strict dependency. If execution records reveal that serial waits and excessive retries repeatedly violate the latency requirement, the L1 agents can revise their execution policies to enable parallel processing of these tasks and limit retries according to the remaining time budget. Once validated, the revised task scheduling and retry rules are retained for subsequent user requests.} 

\subsubsection{Evolution of the Orchestrator Agent}
\label{sec:evolution-breadth}
 {At L2, self-evolution improves how the orchestrator agent interprets user intent, identifies capability gaps, and designs wireless capabilities. Based on feedback from previously designed solutions, the agent can revise its task-decomposition rules, capability checks, and design strategies to support both \textit{breadth} and \textit{depth} evolution.}

For \textit{breadth evolution}, consider the aforementioned UAV service that requires estimating the direction of an RF beacon, a capability not previously supported by the network. As illustrated in Fig.~\ref{fig:agent-self-evolution}, the L2 agent can develop a new angle-of-arrival (AoA) estimation skill that takes IQ snapshots and array geometry as inputs, performs array calibration and timestamp-consistency checks, and invokes MUSIC to produce a direction estimate with an associated confidence score. Feedback from unsuccessful designs, such as those omitting calibration, can further improve the agent's capability checks and design rules for subsequent sensing tasks.

For \textit{depth evolution}, the L2 agent can improve an existing image-delivery capability to reduce latency while preserving the required task performance. For example, when UAV inspection only requires object detection, the agent can reconsider the original full-image transmission design and develop a goal-oriented communication skill that transmits task-relevant features instead. This update also improves the agent's capability-design strategy by incorporating downstream task requirements into communication design. The proposed skills and design updates are then evaluated through sandbox validation, with successful changes retained for subsequent capability development.

\subsubsection{Sandbox Validation and World Models}
\label{sec:wireless-world-model}
To improve the efficiency of self-evolution, the agents, both orchestrator and functional,  first evaluate their candidate updates in a shared sandbox rather than directly deploying them in the real wireless network. This provides a virtual validation stage for assessing potential performance improvements before real-world testing and integration.

A \emph{sandbox} provides an isolated environment in which candidate updates can be tested individually while keeping other components unchanged. The agents at L1 and L2 use this shared environment to evaluate their respective updates based on recorded execution trajectories and predictions, facilitated by a \emph{wireless world model}. In general, a world model is a learned representation of an environment that predicts its behavior under candidate actions~\cite{Ha2018WorldModels}. In wireless networks, such models can predict radio conditions or service outcomes given scene or network states, providing useful information for candidate evaluation. 

Within the sandbox, candidate updates and their existing counterparts are evaluated on the same tasks under comparable resource constraints to assess accuracy, latency, and resource consumption. Candidates that fail to meet the requirements are revised and re-evaluated, while those passing virtual validation proceed to testing in the real wireless network. Successful updates are then integrated and retained for subsequent operation. The resulting real-world measurements also provide feedback for further capability development at L2 and execution-policy refinement at L1, while supporting the calibration of wireless world models for subsequent validation rounds. Together, these processes form a continuous loop of capability development, validation, and integration.

%% file: sections/section4.tex
\section{Feasibility of Self-Evolving Agentic Wireless Networks - Case Studies}
\label{sec:casestudies}
This section examines three representative studies that illustrate key capabilities for realizing self-evolving agentic wireless networks. Section 4.1 illustrates with an example how to develop a multi-modal wireless world model. Section 4.2 presents a case study of automatically develop executable wireless algorithms that can serve as L1 functional agents, and Section 4.3 explores automated workflow development for the L2 orchestrator agent. For each study, we introduce its underlying mechanism, experimental results, and contribution to the proposed architecture, as summarized in Table~\ref{tab:case-roles}. While demonstrating complementary capabilities, these studies are evaluated independently and do not yet constitute an integrated end-to-end self-evolving wireless network.

\begin{table*}[!htbp]
    \centering
    \caption{Representative studies and their contributions
    to the proposed self-evolving agentic wireless network.}
    \label{tab:case-roles}
    \renewcommand{\arraystretch}{1.2}
    \footnotesize
    \setlength{\tabcolsep}{4pt}
    \begin{tabularx}{\textwidth}
    {@{}>{\raggedright\arraybackslash}p{0.16\textwidth}
    >{\raggedright\arraybackslash}p{0.26\textwidth}
    >{\raggedright\arraybackslash}p{0.25\textwidth}
    >{\raggedright\arraybackslash}X@{}}
        \hline
        Case &
        Architectural correspondence &
        Reusable capability &
        Evaluation evidence \\
        \hline

        Point2Radio &
        Wireless world model
        (Section~\ref{sec:wireless-world-model}) &
        Reusable transmitter-conditioned scene representation
        and radio-field query decoders &
        Zero-shot indoor prediction, outdoor prediction
        accuracy, and sparse-observation adaptation \\

        \hline

        SiteEvo &
        L0: Wireless Tools and Algorithms &
        Site-adaptive MIMO detector with fixed program
        structure and learned parameters &
        Detection BER, block-level computational cost,
        and cross-site transfer \\

        \hline

        WirelessAgent++ &
        Evolution of L1 Task Execution Agents
        (Sections~\ref{sec:execution-agents}
        and~\ref{sec:evolution-depth}) &
        Reusable task-specific executable workflows
        combining reasoning and tool invocation &
        WirelessBench validation scores, ablation results,
        and API costs \\

        \hline
    \end{tabularx}
\end{table*}


\FloatBarrier
\subsection{Wireless World Model: Point2Radio}
\label{sec:case-p2r}

Point2Radio~\cite{Wen2026Point2Radio} provides a concrete
example of the wireless world model introduced in
Section~\ref{sec:wireless-world-model}. Complementing earlier
work on radio-field reconstruction and 3D radio mapping
with Gaussian splatting~\cite{11044513,wen2026bridging},
it predicts radio fields at queried receiver locations in
unseen scenes from scene geometry, material information,
and transmitter configurations. Such predictions provide
L1 and L2 agents with environmental information for task
planning and candidate capability assessment, particularly
where radio measurements are sparse or unavailable.

\begin{figure}[!htb]
    \centering
    \includegraphics[width=0.6\linewidth]
    {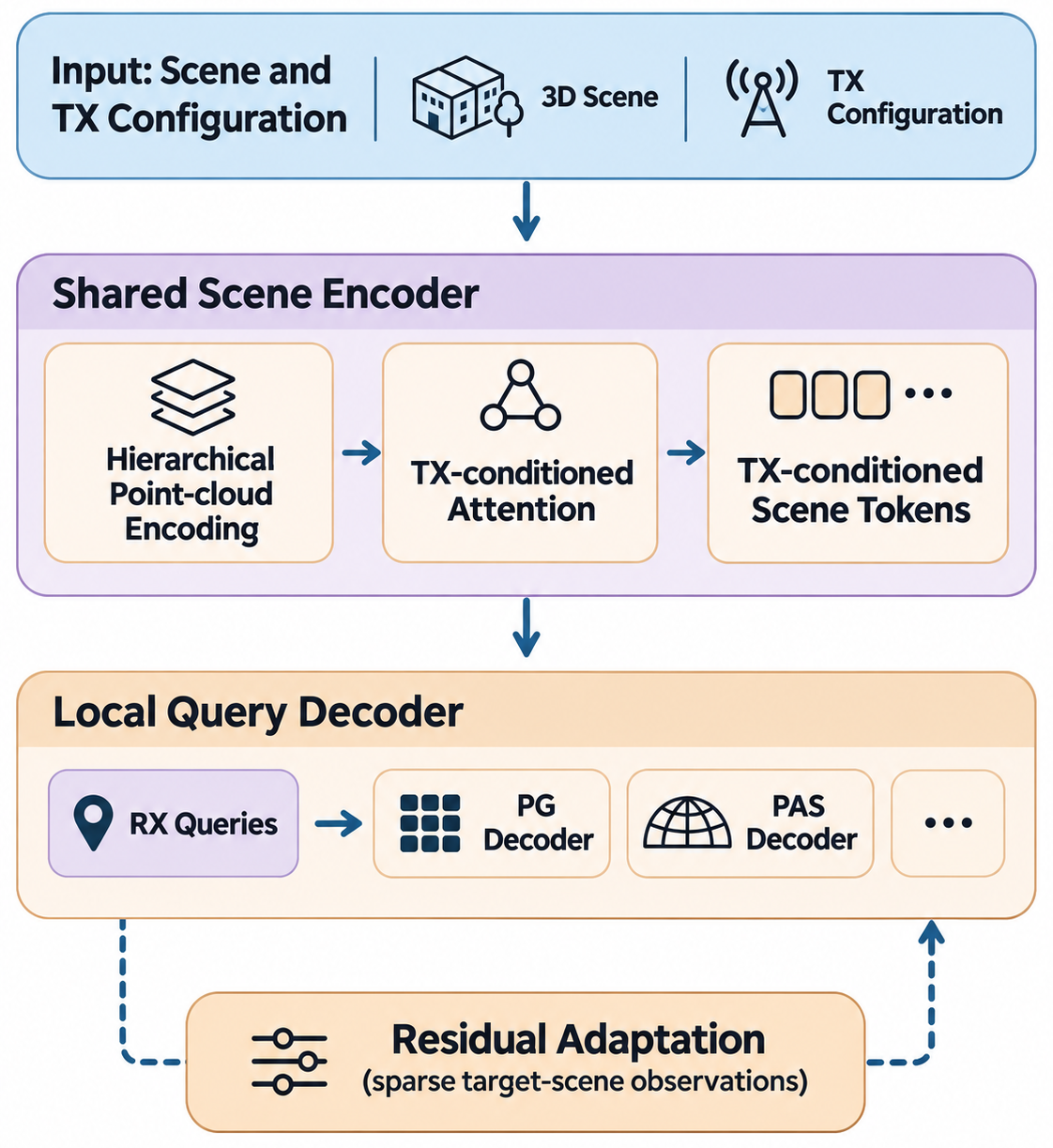}
    \caption{Architecture of Point2Radio for wireless world
    modeling. A 3D scene with material information and
    transmitter (TX) configuration are encoded into a reusable
    TX-conditioned scene representation through hierarchical
    point-cloud encoding and TX-conditioned attention.
    Receiver (RX) queries are processed by task-specific
    decoders, including path gain (PG), power angular spectrum
    (PAS), and potential extensions to other radio prediction
    tasks. Optional residual adaptation leverages sparse
    target-scene observations to refine predictions.}
    \label{fig:p2r-arch}
\end{figure}

As illustrated in Fig.~\ref{fig:p2r-arch}, Point2Radio enriches scene geometry with material attributes and combines hierarchical point-cloud tokenization with transmitter-conditioned attention to construct a reusable radio-field representation. Task-specific decoders aggregate nearby scene tokens to predict different radio quantities, including path gain (PG) and power angular spectra (PAS), while the encoded representation can be reused across receiver queries without repeated scene encoding~\cite{Wen2026Point2Radio}. A lightweight residual adaptation mechanism further incorporates sparse target-scene observations to refine local predictions.

\begin{figure}[!htb]
    \centering
    \includegraphics[width=0.9\linewidth,height=0.60\textheight,keepaspectratio]
    {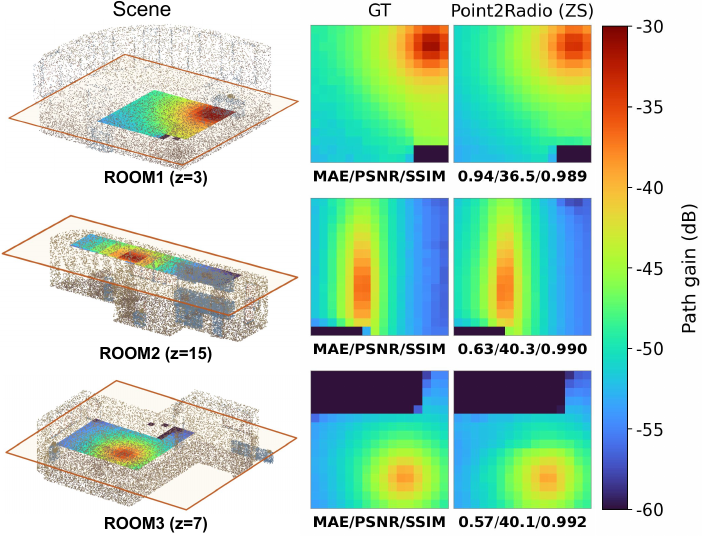}
    \caption{Zero-shot indoor path-gain prediction on
    held-out rooms: point cloud and queried height slice
    (left), ground truth (middle), and Point2Radio
    prediction (right).}
    \label{fig:p2r-vis}
\end{figure}

The effectiveness of Point2Radio is demonstrated in both indoor and outdoor evaluations. Fig.~\ref{fig:p2r-vis} shows that its zero-shot PG predictions capture the main spatial variations in unseen rooms from the Procedural Radio--Image Scene Multimodality (PRISM) dataset without target-room radio measurements. For outdoor path-loss prediction, after training on outdoor data, Point2Radio achieves lower root mean square error (RMSE) and normalized mean square error (NMSE), and higher structural similarity index measure (SSIM) than RadioDiff-3D~\cite{Wang2025RadioDiff3D} on the same UrbanRadio3D test regions, with further improvements from sparse observations, as shown in Table~\ref{tab:urban-pl}.

\begin{table}[!htbp]
    \centering
    \caption{Outdoor path-loss prediction on UrbanRadio3D
    test regions.}
    \label{tab:urban-pl}
    \renewcommand{\arraystretch}{1.1}
    \footnotesize
    \setlength{\tabcolsep}{3pt}
    \begin{tabular}{@{}llccc@{}}
        \hline
        Observed & Method & RMSE$\downarrow$
        & NMSE$\downarrow$ & SSIM$\uparrow$ \\
        \hline
        0\% & RadioDiff-3D & 0.1325 & 0.3472 & 0.6453 \\
        0\% & Point2Radio
        & \textbf{0.0496} & \textbf{0.0225}
        & \textbf{0.8743} \\
        \hline
        10\% & RadioDiff-3D & 0.0481 & 0.0550 & 0.8187 \\
        10\% & Point2Radio
        & \textbf{0.0419} & \textbf{0.0156}
        & \textbf{0.9144} \\
        \hline
    \end{tabular}
\end{table}

For the proposed self-evolving agentic wireless network, Point2Radio illustrates how learned propagation knowledge can become a reusable predictive capability for agent planning and candidate evaluation. Its measurement-based adaptation provides a means of improving an existing predictive capability (\textit{depth evolution}), while extending the shared representation to additional radio quantities illustrates the potential for supporting new prediction tasks (\textit{breadth evolution}). These capabilities provide useful building blocks for network self-evolution, although Point2Radio itself does not implement the complete self-evolution loop.

\FloatBarrier
\subsection{Wireless Algorithm Development: SiteEvo}
\label{sec:case-siteevo}
SiteEvo~\cite{Guo2026SiteEvo} illustrates how agent-driven algorithm development  { can support L1 functional agents in improving wireless capabilities.} Focusing on massive multiple-input multiple-output (MIMO) detection, it autonomously discovers site-adaptive detector programs by exploring both algorithmic structures and their trainable parameters, rather than merely tuning parameters within a predefined algorithm. The resulting executable detectors can be retained as L0 tools for subsequent use.

\begin{figure}[!htb]
    \centering
    \IfFileExists{figures/siteevo_vertical.pdf}{
        \includegraphics[width=0.6\linewidth]
        {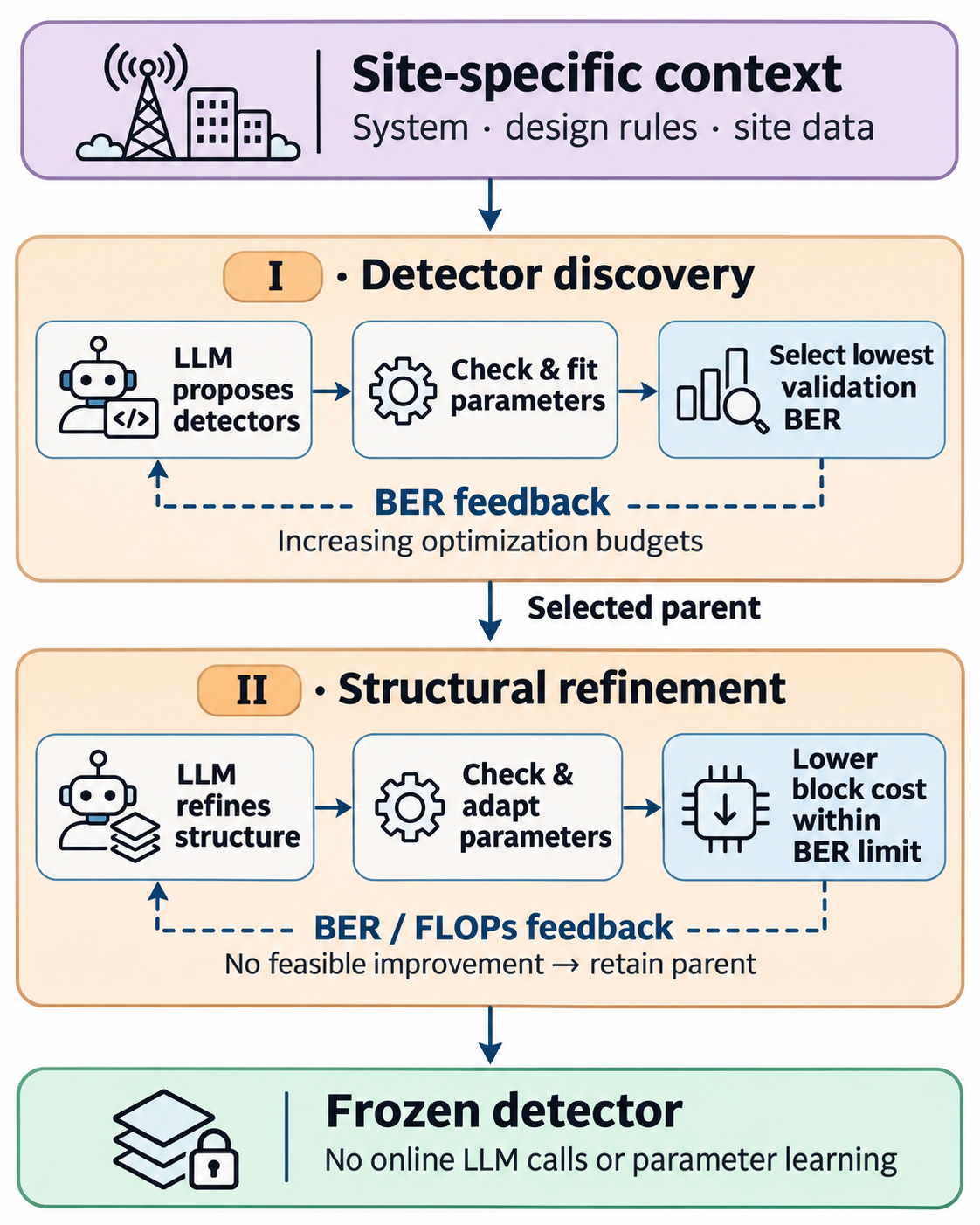}
    }{
        \includegraphics[width=0.6\linewidth]
        {figures/siteevo.png}
    }
    \caption{SiteEvo for wireless tools and algorithms.
    Site-specific evidence guides Stage~I detector-program
    discovery and Stage~II structural refinement. Validation
    BER guides detector discovery, while a BER constraint
    governs the subsequent reduction in computational
    cost. The selected detector is frozen for deployment
    as a reusable executable wireless tool.}
    \label{fig:siteevo}
\end{figure}

As illustrated in Fig.~\ref{fig:siteevo}, SiteEvo follows a two-stage development process. In Stage~I, a large language model (LLM) generates candidate detector programs, which undergo execution checks and numerical parameter learning through a communication-system backend. Validation bit error rate (BER) feedback guides subsequent program generation and selection, with additional optimization allocated to promising candidates. Stage~II further refines the selected detector structure to reduce computational cost while satisfying a BER constraint. The resulting detector code and learned parameters are then fixed for deployment.

SiteEvo is evaluated across three synthetic channel environments: clustered geometric multipath (Site~A), rank-deficient double scattering (Site~B), and correlated Rayleigh fading (Site~C), using quadrature phase-shift keying (QPSK) and perfect channel state information (CSI). Stage~I achieves lower BER than OAMP-Net across all three sites, while Stage~II further reduces computational cost under the validation-BER constraint. As shown in Table~\ref{tab:siteevo-results}, Site~A achieves a reduction in block-level floating-point operations (FLOPs) from $1.15\times10^9$ to $0.95\times10^9$, with only a small increase in test BER. Cross-site transfer experiments further reveal that the discovered detector structures remain environment-dependent, as parameter fine-tuning alone does not eliminate the performance gap between detectors developed for different sites.

\begin{table}[!htbp]
    \centering
    \caption{SiteEvo test BER at 3~dB and computational
    cost for a 200-symbol block~\cite{Guo2026SiteEvo}.
    BER and FLOPs are reported in units of $10^{-4}$
    and $10^9$, respectively.}
    \label{tab:siteevo-results}
    \renewcommand{\arraystretch}{1.1}
    \footnotesize
    \begin{tabular}{@{}llrr@{}}
        \hline
        Site & Detector & BER$\downarrow$ & FLOPs$\downarrow$ \\
        \hline
        A & OAMP-Net & 64.12 & 2.59 \\
          & Stage I  & 3.49  & 1.15 \\
          & Stage II & 3.69  & 0.95 \\
        \hline
        B & OAMP-Net & 2.89 & 1.96 \\
          & Stage I  & 1.14 & 1.12 \\
          & Stage II & 0.95 & 0.81 \\
        \hline
        C & OAMP-Net & 1.50 & 2.59 \\
          & Stage I  & 0.34 & 1.87 \\
          & Stage II & 0.34 & 1.23 \\
        \hline
    \end{tabular}
\end{table}

Within the proposed architecture, SiteEvo illustrates how L1 functional agents can develop and evaluate improved wireless algorithms in response to capability requirements identified at L2. Its iterative program discovery and performance-constrained refinement provide a concrete mechanism for improving existing MIMO detection capabilities (\textit{depth evolution}), while the resulting executable detectors can be retained as reusable L0 tools.

\FloatBarrier
\subsection{Agent Workflow Development: WirelessAgent++}
\label{sec:case-wa}
WirelessAgent++~\cite{Tong2026WirelessAgentPP} illustrates how automated workflow development  { can support the orchestration capabilities of L2 agents, which organizes reasoning and functional capabilities to fulfill service requirements.} Rather than relying on manually designed workflows, WirelessAgent++ treats an agent's reasoning and tool-use procedures as searchable executable programs. 

\begin{figure}[!htb]
    \centering
    \IfFileExists{figures/wirelessagent_vertical.pdf}{
        \includegraphics[width=0.6\linewidth]
        {figures/wirelessagent_vertical.pdf}
    }{
        \includegraphics[width=0.6\linewidth]
        {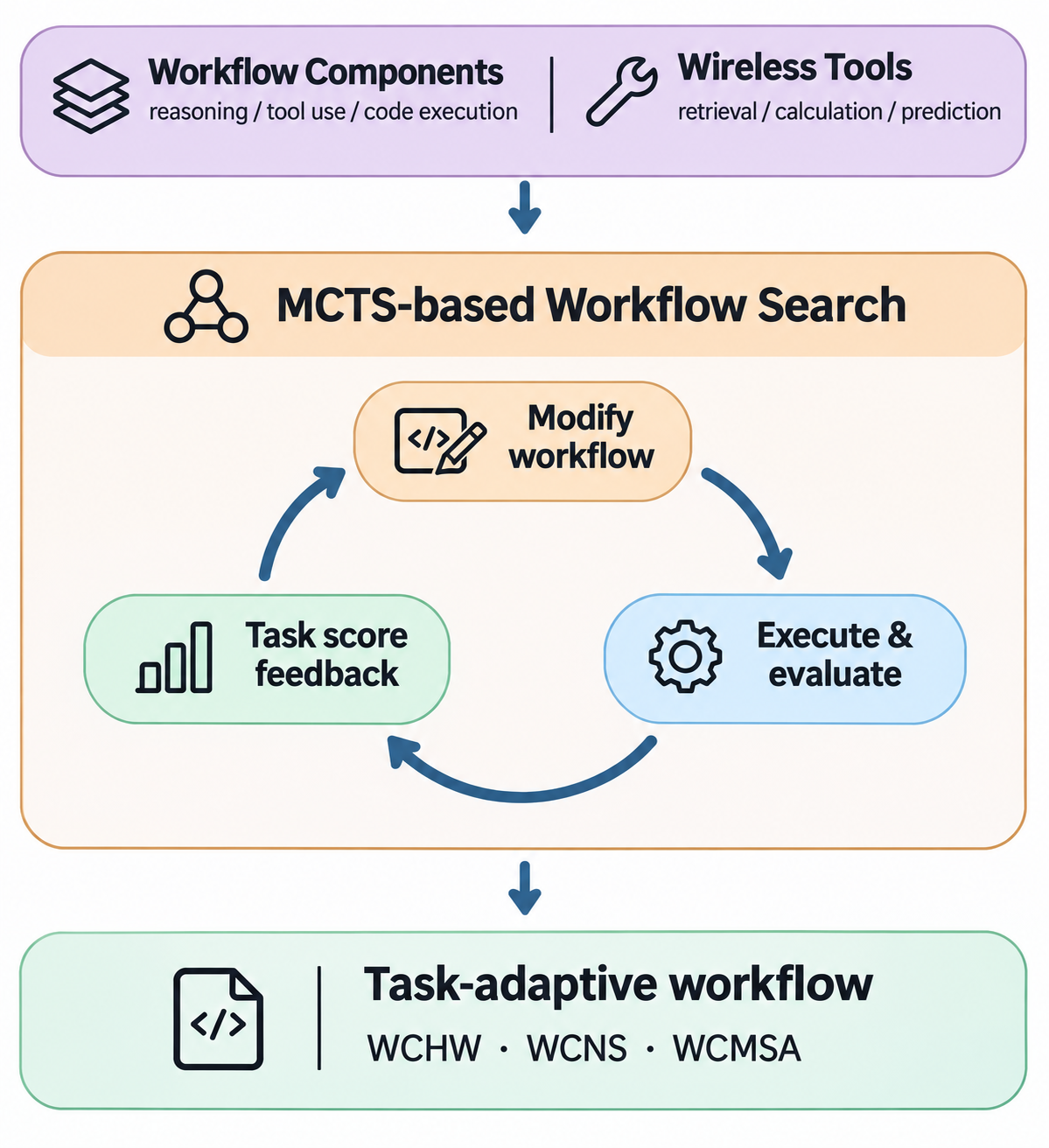}
    }
    \caption{WirelessAgent++ for the evolution of task
    execution agents. Candidate workflows are generated
    through LLM-based modifications, evaluated on
    WirelessBench, and iteratively refined through
    MCTS-guided feedback. The selected task-specific
    executable workflows can be retained for subsequent
    task execution.}
    \label{fig:wa-framework}
\end{figure}

As illustrated in Fig.~\ref{fig:wa-framework}, WirelessAgent++ combines a workflow search space with a domain-adapted Monte Carlo tree search (MCTS) algorithm. The search space includes reasoning, tool-use, code-execution, and self-consistency operators, together with wireless-domain tools for numerical calculation, channel prediction, and mobility prediction. During the search, a large language model (LLM) proposes modifications to candidate workflows, which are executed and evaluated on WirelessBench. The resulting task scores and execution logs guide subsequent iterations, enabling the refinement of both reasoning procedures and tool-calling strategies.

WirelessAgent++ is evaluated on three tasks: wireless communication homework, network slicing, and mobile service assurance. As shown in Table~\ref{tab:wa-trajectory}, workflow search improves validation performance across these tasks, with the largest gains following the introduction of domain-specific tools. For example, ray tracing provides channel estimates for network slicing, while mobility and channel predictions are combined to support mobile service assurance. Subsequent search iterations further refine prompts and tool-calling procedures. Removing domain-specific tools reduces the best validation accuracy on the homework task from $81.78\%$ to $62.44\%$, highlighting their contribution to workflow performance.

\begin{table}[!htbp]
    \centering
    \caption{WirelessAgent++ validation trajectories and
    search API costs~\cite{Tong2026WirelessAgentPP}.
    Scores (\%) represent accuracy for homework and
    task-specific composite scores for slicing and
    assurance. Best denotes the best validation score
    found during workflow search.}
    \label{tab:wa-trajectory}
    \renewcommand{\arraystretch}{1.1}
    \footnotesize
    \setlength{\tabcolsep}{4pt}
    \begin{tabular}{@{}lrrrr@{}}
        \hline
        Task & Seed & After tools & Best & Cost (USD) \\
        \hline
        Homework  & 62.44 & 80.86 & 81.78 & 4.95 \\
        Slicing   & 61.30 & 90.50 & 92.18 & 0.99 \\
        Assurance & 65.76 & 93.59 & 96.89 & 1.05 \\
        \hline
    \end{tabular}
\end{table}

For the proposed architecture, WirelessAgent++ illustrates how the reasoning and tool-use strategies of L2 orchestrator agents can be systematically developed and improved, rather than remaining fixed after deployment. The resulting workflows can be retained to support subsequent task orchestration and execution through L1 functional agents. This primarily illustrates a mechanism for \textit{depth evolution} by improving performance on existing tasks, while the application to different wireless tasks suggests its potential for broader capability development. 

\FloatBarrier
\subsection{From Complementary Capabilities to Network-Level Self-Evolution}
\label{sec:case-reading}
The three studies provide complementary building blocks for the proposed architecture. Point2Radio supports wireless world modeling, SiteEvo illustrates algorithm development for L1 functional agents, and WirelessAgent++ demonstrates workflow development relevant to L2 orchestration. Together, they illustrate how predictive models, wireless algorithms, and agent workflows can be developed and improved towards the wireless network-level depth evolution and breadth evolution. So far, these capabilities have been demonstrated independently rather than as part of an integrated self-evolving wireless network.

Realizing network-level self-evolution requires further advances in both system integration and autonomous capability development. A unified framework is needed to coordinate updates across different agents and tools, validate candidate improvements through shared sandboxes and real-world testing, and retain successful changes for subsequent operation. More importantly, emerging techniques for \emph{recursive self-improvement (RSI)} could be embedded for self-evolution:  enabling the network to continually improve  its capabilities by refining the strategies through which future improvements are identified, developed, and evaluated. We wish our vision would lead to a new wave of innovations in wireless networks, and following are some open problems.

%% file: sections/section6_challenges.tex
\section{Conclusion and Open Problems}
\label{sec:6}
This article presented a vision of \textit{self-evolving agentic wireless networks}, in which networks continuously advance their capabilities beyond preplanned generational upgrades. Building on agentic intelligence and human contributions, the proposed architecture enables agents to autonomously develop, validate, and retain capability improvements, supporting both \textit{depth} and \textit{breadth evolution}. In particular, self-evolution extends existing agentic capabilities through iterative improvements to L2 capability design and L1 functional execution, supported by sandbox validation, real-world feedback, and capability retention. The case studies of Point2Radio, SiteEvo, and WirelessAgent++ illustrate complementary advances in wireless world modeling, algorithm development, and agent workflow design, providing promising building blocks for realizing this vision.


\subsection{Human Expertise and Accountability}
When agents can formulate objectives and discover implementations, human contributions need not take the form of complete, manually engineered solutions. However, delegating development also creates a potential gap between responsibility and practical understanding. Engineers may remain accountable for capabilities they did not design and that continue to change. Reduced involvement in routine implementation could weaken the experience needed to diagnose failures, while interactions among user, operator, and vendor agents may make conflicting priorities harder to resolve. The challenge is therefore not simply to retain humans in the process, but to determine which judgments require human expertise and how that expertise can remain effective.

Research should develop interfaces that connect human intent and technical proposals to inspectable development evidence, service impacts, and known limitations. Professional training should combine wireless expertise with experimental design, AI evaluation, and physical verification, enabling practitioners to challenge agent-generated results independently. Explicit delegation boundaries and risk-based escalation could allow routine development to proceed autonomously while reserving consequential conflicts for accountable human resolution. Responsibility should be matched by access to evidence and authority to suspend or reverse changes; otherwise, oversight may become nominal even as formal accountability remains.

\subsection{Reliable and Secure Data for Evolution}
Capability evolution requires experience beyond routine network operation, which may underrepresent unfamiliar conditions and rare failures. Additional measurements can be costly, while wireless world models can supplement real observations with predicted radio responses and imagined action-conditioned trajectories for capability development. However, synthetic experience may propagate systematic model errors rather than correct them. The challenge is to determine which measurements to acquire and which scenarios to generate according to development needs. Depth-oriented refinement requires evidence that distinguishes small performance gains, whereas breadth-oriented development demands coverage of previously unsupported conditions. Physics-consistency checks, calibration against fresh measurements, and uncertainty-aware data selection are essential to balancing data utility, reliability, and acquisition costs.

Data reliability also raises privacy and security concerns. Experience shared across agents or services may expose sensitive user or infrastructure information, while compromised records can contaminate successive capability updates. Synthetic data do not inherently eliminate these risks. Safeguards such as authenticated data sources, provenance tracking, access controls, and privacy-preserving learning are therefore needed throughout the data lifecycle. Their effectiveness must be evaluated alongside data utility, ensuring that protection mechanisms do not compromise the rare events and fine-grained relationships essential for reliable network evolution.

\subsection{Evaluation of Sustained Capability Gains}
Foundation models, agent harnesses, wireless world models can all change. An update may alter not only network behavior but also how subsequent development objectives are formulated, candidates are generated, and evidence is collected. Apparent progress can arise from exploiting model inaccuracies, repeatedly adapting to familiar tests, or evaluating an easier objective rather than developing a better capability. The central challenge is to maintain credible evaluation while both the development process and its outputs evolve.

Agents may derive task-specific evaluation procedures, but these procedures should remain traceable to independently established service commitments and acceptance requirements. Candidate generation and validation should use appropriately separated evidence, with measured outcomes or trusted evaluation environments providing checks beyond the development model’s predictions. Versioned components and separate as well as joint testing can help attribute gains and regressions. Longitudinal assessment should then establish whether depth-oriented gains persist, breadth-oriented extensions work under new conditions, and previously committed services remain supported. Evaluation across tasks, sites, and user groups is needed to distinguish sustained network progress from improvements confined to selected benchmarks.

\subsection{Deployment Costs and Compatibility}
Continuous capability development introduces recurring costs for data acquisition or generation, model queries, search, training, validation, and integration. These workloads may compete with operational services or exceed the value of further improvement. Meanwhile, independently evolving functions can invalidate one another’s assumptions, even when each passes local tests. The challenge is to decide when to refine, compose, develop, reuse, or retire capabilities, while coordinating changes across an already deployed network.

The case studies suggest separating expensive development from operational execution and reusing validated models, programs, and workflows where appropriate. Event-triggered development and selective allocation and validation budgets could limit unnecessary work. Explicit capability dependencies, versioned interfaces, and compatibility checks could support coordinated deployment, while staged activation and recovery mechanisms reduce disruption. Decisions should compare the expected performance gains or newly supported services with lifecycle costs, including maintenance and future integration. The objective is not to maximize the frequency of updates, but to achieve useful capability growth at an affordable cost while preserving interoperable operation.